\documentclass[aps,10pt,prl,twocolumn,superscriptaddress,noeprint,longbibliography,floatfix,footinbib]{revtex4-2}
\PassOptionsToPackage{%
  pdfstartview=FitH,
  breaklinks=true,
  bookmarks=true,
  colorlinks=true,
  anchorcolor=black,
  citecolor=blue,
  filecolor=black,
  menucolor=black,
  urlcolor=blue,
  linkcolor=blue
}{hyperref}
\AtBeginDocument{%
    \def\equationautorefname~#1\null{Eq.~(#1)\null}%
  }

\usepackage{graphicx}
\usepackage{bm}
\usepackage{amsmath, amssymb}
\usepackage{booktabs}
\usepackage{mathrsfs}
\usepackage{makecell}
\usepackage[normalem]{ulem}
\usepackage{pifont}
\usepackage{comment}

\usepackage[mathscr]{euscript}
\usepackage{multirow}
\usepackage{physics}
\usepackage{siunitx}
\usepackage{placeins}
\usepackage{longtable}
\usepackage{orcidlink} 
\usepackage{nicefrac}
\usepackage{appendix}
\usepackage{mathtools}
\usepackage{tikz}
\usetikzlibrary{arrows.meta, positioning, calc, decorations.pathmorphing}
\usepackage{pgfplots}
\usepackage{multibib}
\newcites{SM}{Supplemental References}

\newcommand{\panelref}[2]{\hyperref[#1]{\autoref*{#1}(#2)}}

\usepackage{soul,xcolor}
\newcommand{\deleted}[1]{}     
\setstcolor{red}
\definecolor{lightblue}{rgb}{.90,.95,1}
\definecolor{greeny}{rgb}{0.9,1,0}
\sethlcolor{greeny}
\definecolor{grey}{gray}{0.55}

\begin{document}

\title{Hexagonal Ground States of Spin-1/2 XXZ Pyrochlore Antiferromagnets: 
\\ Implications for Cerium-based Dipolar-Octupolar  Pyrochlores}
\author{Robin Sch\"afer \orcidlink{0000-0001-9728-2371}}
\affiliation{Department of Physics, Harvard University, Cambridge, MA 02138, USA}
\author{Imre Hagym\'asi}
\affiliation{Institute for Solid State Physics and Optics, HUN-REN Wigner Research Centre for Physics, Budapest H-1525 P.O. Box 49, Hungary}
\author{Rajiv R. P. Singh}
\affiliation{Department of Physics, University of California, Davis, California 95616, USA}
\author{Michel J. P. Gingras}
\affiliation{Department of Physics and Astronomy, University of Waterloo, Waterloo, Ontario, N2L 3G1, Canada}
\affiliation{Waterloo Institute for Nanotechnology, University of Waterloo, Waterloo, Ontario, N2L 3G1, Canada}
\author{Johannes Reuther}
\affiliation{Helmholtz-Zentrum Berlin f\"ur Materialien und Energie, Hahn-Meitner-Platz 1, 14109 Berlin, Germany}
\affiliation{Dahlem Center for Complex Quantum Systems and Fachbereich Physik, Freie Universit\"at Berlin, Arnimallee 14, 14195 Berlin, Germany\looseness=-1}

\begin{abstract} 
Rare-earth pyrochlores with effective spin-1/2 degrees of freedom residing on a lattice of corner-sharing tetrahedra offer a promising setting for the search for exotic quantum states of matter. 
Their identification, however, is hindered both by the computational challenge of establishing ground states beyond perturbative regimes and by the difficulty of distinguishing candidate states experimentally. 
Using a combination of numerical techniques, we present strong evidence that the spin-1/2 pyrochlore antiferromagnet hosts an extended symmetry-broken valence-bond crystal phase formed from  resonating hexagons. 
Our data suggest that this hexagon state persists along the XXZ line from the Heisenberg to the XX point, making it directly relevant to dipolar-octupolar magnets such as Ce$_2$Zr$_2$O$_7$. 
Despite its broken lattice symmetry, the hexagon state exhibits short-ranged two-spin correlations and diffuse neutron scattering closely resembling that expected for the much-studied quantum spin-ice state. 
A key distinction is that quantum spin ice is expected to host a gapless emergent photon, whereas the hexagon state exhibits a finite excitation gap, for which we provide a quantitative estimate.
Remarkably, our estimate is close to the gap recently inferred for Ce$_2$Zr$_2$O$_7$ from fits of its magnetic heat capacity assuming gapped excitations.
\end{abstract}

\date{\today}

\maketitle

Frustration can foster novel forms of organization in quantum magnets, stabilizing exotic phases that evade conventional magnetic order~\cite{Springer_frust}.
Lacking an experimentally accessible order parameter, such phases are typically identified through characteristic signatures in spin correlations and excitation spectra, which finite-temperature effects and disorder can obscure in real materials.
A prominent setting in which these challenges arise is the pyrochlore antiferromagnet~\cite{gardnerMagneticPyrochloreOxides2010,hallasExperimentalInsightsGroundState2018,rauFrustratedQuantumRareEarth2019,smithExperimentalInsightsQuantum2025}, which can host quantum spin ice (QSI), a \(U(1)\) quantum spin liquid governed at low energies by an emergent \(U(1)\) gauge theory analogous to quantum electrodynamics~\cite{pyrochlore_photons_balents,gingrasQuantumSpinIce2014}.
Beyond the absence of magnetic Bragg peaks, QSI is predicted to support a linearly dispersing emergent photon, yielding a cubic contribution to the low-temperature magnetic specific heat, while its algebraic spin correlations produce quantum-suppressed pinch-point features in the static structure factor~\cite{seeing_the_light}.
Despite substantial experimental progress on leading candidate materials, establishing this combination of signatures unambiguously remains challenging~\cite{gingrasQuantumSpinIce2014,rauFrustratedQuantumRareEarth2019,smithExperimentalInsightsQuantum2025}.

\begin{figure}[t]
  \centering
  \includegraphics[width=\columnwidth]{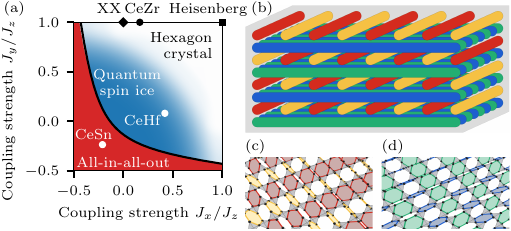}
  \caption{
    (a)~Schematic phase diagram of the nearest-neighbor spin-$1/2$ XYZ model on the pyrochlore lattice as a function of $J_x/J_z$ and $J_y/J_z$: All-in-all-out order (red), quantum spin ice (blue), and hexagon crystal (white).
    The all-in-all-out to spin-ice phase boundary is from Ref.~\cite{benton_ground_2020}.
    Markers indicate the XX and Heisenberg antiferromagnets, as well as estimates for Ce$_2B_2$O$_7$ with $B =$~Zr~\cite{smith_case_2022}, Hf~\cite{smith_two_2025}, and Sn~\cite{smith_zero_2026}.
    The Zr estimate lies close to the $U(1)$-symmetric XXZ line and is indicated on it.
    The phase diagram is symmetric under $J_x \longleftrightarrow J_y$, but markers are shown only once for clarity.
    (b)~Layered ``Jenga'' structure of the hexagon crystal. 
    Each rod represents one of the four hexagon orientations.
    (c,~d)~Microscopic realization of hard hexagons within a single layer.
    }
    \label{fig:1}
\end{figure}

The difficulty of establishing a QSI ground state unambiguously given the current experimental data raises the question of whether alternative non-magnetic ground states may account for the available observations.
A particularly compelling candidate is a family of valence-bond crystals (VBCs) built from non-overlapping resonating hexagons, proposed for the pyrochlore Heisenberg antiferromagnet~\cite{schafer_abundance_2023}.
These hexagons tile the pyrochlore lattice in layered ``Jenga'' patterns, as illustrated in \panelref{fig:1}{b-d}, with strong quantum correlations within each hexagon but highly frustrated couplings between neighboring hexagons, leaving them effectively weakly coupled.
Their localized, gapped excitations suggest that such states may remain stable over a finite region of parameter space, raising the possibility that they may also occur in materials considered candidates for QSI.
To investigate this possibility, we consider the nearest-neighbor spin-$1/2$ XXZ model on the pyrochlore lattice,
\begin{equation}
    H=
    \sum_{\langle i,j\rangle}
    \left[
    J\left(S_i^x S_j^x+S_i^y S_j^y\right)
    +J_z S_i^zS_j^z
    \right],
    \label{eq:H}
\end{equation}
focusing on the XX point, $J_z=0$, and its vicinity.
This regime is relevant to the dipolar-octupolar pyrochlore Ce$_2$Zr$_2$O$_7$~\cite{gaudet_quantum_2019,Gao2019,smith_case_2022,bhardwaj_sleuthing_2022,smith_quantum_2023,smith_single_2025,gao2025}.
Its estimated nearest-neighbor exchanges place it near the XX limit, with two nearly equal dominant antiferromagnetic couplings~\cite{smith_case_2022} [see \panelref{fig:1}{a}].
While QSI is theoretically well established near the Ising limit~\cite{pyrochlore_photons_balents,gingrasQuantumSpinIce2014} and several studies suggest a tendency toward VBC formation at the Heisenberg point~\cite{HagymasiPossibleInversion,Astrakhantsev2021,schafer_abundance_2023,cheng_closely_2026}, the intervening easy-plane regime remains comparatively unexplored~\cite{Benton2018,Schaden2025}.

Combining several numerical methods, we find compelling evidence for a hexagon ground state at the XX point and argue that it persists along the XXZ line, including at the exchange parameters estimated for Ce$_2$Zr$_2$O$_7$.
These results motivate the schematic phase diagram in \panelref{fig:1}{a}.
We further show that this state is consistent with available experimental observations.
Current low-temperature specific-heat data do not clearly distinguish the power-law behavior expected for QSI from the activated behavior of a gapped hexagon state~\cite{gao2025}, and our estimated excitation gap agrees with the energy scale obtained from an activated fit to the data.
Moreover, its short-ranged two-spin correlations produce diffuse neutron-scattering signatures closely resembling those expected for QSI.

\paragraph*{The hexagon states ---}
The hexagon states form a family of VBCs in which every site belongs to exactly one hexagon, with tilings falling into three classes corresponding to stacking along the three cubic axes.
Each layer perpendicular to the stacking direction consists of alternating rods of two hexagon types [e.g., red and yellow or green and blue in \panelref{fig:1}{b-d}], with the four colors representing the possible hexagon orientations.
Within each layer, the two hexagon types can be interchanged independently, yielding a $\mathbb{Z}_2$ degree of freedom per layer.
The number of tilings therefore grows exponentially with the linear system size, rather than the volume.
Distinct tilings are not connected at any finite order in perturbation theory, since transforming one into another requires shifting an entire layer of hexagons.
The smallest unit cell accommodating a complete tiling contains eight hexagons, or 48 sites.

\begin{figure}[t]
  \centering
  \includegraphics[width=\columnwidth]{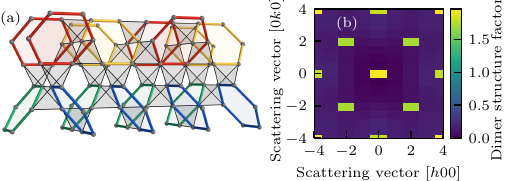}
  \caption{DMRG results for the spin-$1/2$ XX pyrochlore antiferromagnet on a periodic 384-site cluster.
(a) Bond energies on two 48-site unit cells.
The thickness is proportional to magnitude: Strong bonds ($-0.317\,J$) form non-overlapping hexagons; weak bonds ($-0.014\,J$, black) connect them.
The colors indicate the four hexagon orientations.
(b) Dimer--dimer structure factor from DMRG in the $[hk0]$ plane at allowed momenta.
Bragg peaks indicate the translational symmetry breaking.
  }
  \label{fig:2}
\end{figure}

\paragraph*{DMRG at the XX point ---}
We begin with the density matrix renormalization group (DMRG) results for our largest cluster, comprising $N=384$ sites with periodic boundary conditions at the XX point, $J_z=0$.
DMRG is a variational method that represents many-body ground states as matrix product states, with accuracy controlled by the bond dimension $\chi$~\cite{white_1992,white_1993,noack2005,schollwock_review_2011,hallberg_review,hubig_2015}.
Although best suited to one-dimensional gapped systems, it has been successfully applied to two~\cite{white_2d_dmrg} and to three dimensions~\cite{HagymasiPossibleInversion,schaefer_pyrochlore_2020} by mapping the lattice onto a one-dimensional snake path.
At $\chi=10\,000$, we obtain a well-converged wave function with energy density $E/N=-0.345J$.
The distribution of bond energies, $J\langle S_i^xS_j^x+S_i^yS_j^y\rangle$, is shown in \panelref{fig:2}{a}.
These bond energies form a regular pattern of strongly correlated, non-overlapping hexagons matching \panelref{fig:1}{b-d}, with strongly suppressed correlations between hexagons.
The averaged intra-hexagon correlations closely approach those of an isolated hexagon: $-0.317\,J$, $0.199\,J$, and $-0.199\,J$ for nearest, second, and third neighbors, respectively, compared with $-1/3\,J$, $2/9\,J$, and $-2/9\,J$ for an isolated hexagon.
DMRG further allows us to compute the spin gap, which we estimate to be $0.18(9)\,J$ by extrapolating in the inverse bond dimension. 
It is obtained by computing the ground-state energy in the $S^z_{\rm tot}=0$ and $S^z_{\rm tot}=1$ sectors (see SM~\cite{SM}).

\begin{figure*}[t]
  \centering
  \includegraphics[width=2\columnwidth]{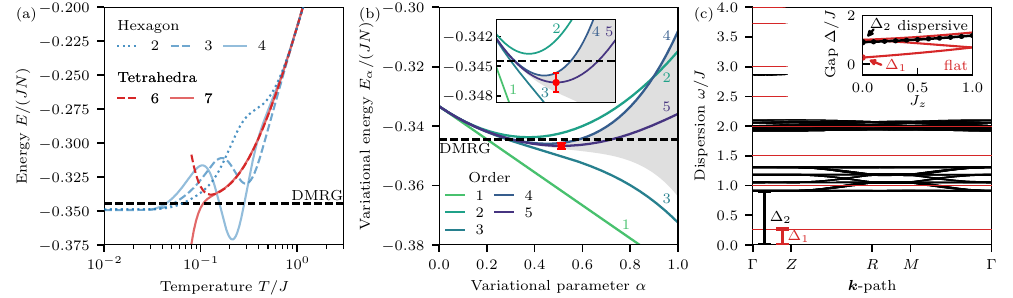}
  \caption{Evidence for the hexagon state at the XX ($J_z=0$) point.
(a) Energy per site as a function of temperature $T$ obtained with NLCE.
The red data correspond to the tetrahedral expansion including clusters of up to seven tetrahedra using the Euler resummation~\cite{schaefer_pyrochlore_2020,schaefer_magnetic_2022}.
The blue data show the hard-hexagon expansion including clusters of up to four hexagons.
The expansion order denotes the number of tetrahedral or hexagonal units.
The dashed black line indicates the ground-state energy obtained from DMRG.
(b) Variational energy obtained from the one-parameter dressing of the hexagonal product states defined in \autoref{eq:Psi_alpha}.
The different curves correspond to successive orders in the expansion parameter $\alpha$.
(c) Dispersion of excitations along a closed path through the Brillouin zone obtained within multi-boson theory~\cite{multiboson_sachdev}.
The calculation is based on a super cell containing 16 hexagons, each with 63 excited states, yielding a total of 1008 bands.
See SM~\cite{SM} for super cell and path through the Brillouin zone.
The inset shows the band minimum of the first three flat bands (red) and the lowest dispersive band (black) as a function of $J_z$.\label{fig:3}
}
\end{figure*}

To characterize the broken lattice symmetries, we evaluate the dimer--dimer correlation function $\langle D_{ij}D_{kl}\rangle$ with
$D_{ij}\equiv S^+_iS^-_j+S^-_iS^+_j$, where $(i,j)$ and $(k,l)$ denote nearest-neighbor bonds.
Its Fourier transform, shown in \panelref{fig:2}{b}, exhibits sharp peaks consistent with long-range VBC order, reflecting broken translational, rotational, and inversion symmetries.
Because inter-hexagon spin correlations are strongly suppressed, the spin structure factor remains diffuse and exhibits no magnetic Bragg peaks.
We also find no evidence for the spin-nematic order proposed in Ref.~\cite{Benton2018}; further details are given in the Supplemental Material (SM)~\cite{SM}.
For \autoref{fig:2}, the path was deliberately chosen to traverse one realization of the non-overlapping hexagons, thereby biasing the calculation toward that pattern.
Among several tested alternative paths, however, this geometry consistently yields the lowest energy (see Ref.~\cite{zenodo} for the precise path).
Moreover, smaller clusters, such as $N=64$, which cannot accommodate a complete (commensurate) hexagon covering, nevertheless develop strong local resonating-hexagon patterns (see SM~\cite{SM}).
Taken together, these observations indicate an intrinsic energetic tendency toward hexagonal order.

\paragraph*{Further evidence for the hexagon state  ---} 
Here we provide further evidence for the stability of the hexagon state by extending the analysis of Ref.~\cite{schafer_abundance_2023}, originally carried out at the Heisenberg point.

We begin by discussing the results from the numerical linked-cluster expansion (NLCE)~\cite{rigol_numerical_2006,rigol_numericalI_2007,rigol_numericalII_2007,tang_a_short_2013,schaefer_pyrochlore_2020,schaefer_magnetic_2022}, which computes thermodynamic observables directly in the thermodynamic limit by systematically expanding the lattice in terms of a chosen building block.
For the pyrochlore lattice, an expansion based on corner-sharing tetrahedra is particularly effective~\cite{schaefer_pyrochlore_2020,schaefer_magnetic_2022}, reaching temperatures below $0.2\,J$.
The resulting energy per site, obtained using Euler resummation through sixth and seventh order, is shown in \panelref{fig:3}{a} (red curves).
Convergence is indicated by agreement between successive orders. 
Once correlations extend beyond the largest represented clusters (seven corner-sharing tetrahedra here), the expansion loses convergence and successive orders rapidly diverge, as is typical in NLCE calculations.

The expansion based on hard hexagons linked by intermediate tetrahedra exhibits qualitatively different behavior.
\panelref{fig:3}{a} shows results through fourth order, corresponding to clusters of up to four connected hexagons.
Above $T= 0.6\,J$, successive orders agree with one another (blue) and with the tetrahedron-based expansion (red).
At lower temperatures they cease to agree, but, unlike the tetrahedron expansion, successive orders do not diverge toward positive or negative infinity.
Despite exhibiting unphysical intermediate-temperature behavior (energy increases upon cooling) all orders \emph{reconverge} as $T\to0$ to an energy consistent with the DMRG estimate.
Remarkably, this implies that the ground-state energies of clusters containing up to four hexagons, and even larger clusters (see SM~\cite{SM}), can be reconstructed from contributions involving at most two hexagons.

The zero-temperature convergence suggests a ground state with short-ranged correlations that is well described by quasi-isolated hexagons.

We decompose the Hamiltonian in \autoref{eq:H} as $H=H_0+V$, where $H_0$ contains all bonds within the individual hexagons of a chosen hard-hexagon configuration.
Since $H_0$ describes a collection of isolated hexagons, its ground state $\vert\Psi_0\rangle$ is a product of the individual hexagon ground states.
$V$ is the complement and contains all bonds connecting different hard hexagons.
To incorporate inter-hexagon correlations, we dress this product state using a one-parameter variational ansatz
\begin{equation}
    \vert\Psi_\alpha\rangle\propto e^{-\alpha V}\vert\Psi_0\rangle,
    \qquad \alpha\in\mathbb{R},
    \label{eq:Psi_alpha}
\end{equation}
which lowers  $\langle V\rangle_\alpha \equiv \langle \Psi_\alpha\vert V\vert \Psi_\alpha\rangle$ at the cost of increasing $\langle H_0\rangle_\alpha \equiv \langle \Psi_\alpha\vert H_0\vert \Psi_\alpha\rangle$.
The total variational energy, $E_\alpha=\langle V\rangle_\alpha + \langle H_0\rangle_\alpha$, is expanded in powers of $\alpha$ and shown in \panelref{fig:3}{b}.
It exhibits a clear, well-converged minimum lying even below the finite-bond-dimension DMRG estimate shown in black.
While DMRG generally faces challenges in three spatial dimensions, the fact that a lower energy can be achieved with a single variational parameter is remarkable and further supports our interpretation of the ground state in terms of weakly coupled hexagons.
This energy provides a variational upper bound in the thermodynamic limit.

We further probe the stability of the hexagon state through its excitation spectrum using multi-boson theory~\cite{multiboson_sachdev}.
Each hard hexagon is taken in its ground state as the vacuum, while its $2^6-1=63$ excited states define distinct bosonic flavors.
Inter-hexagon couplings generate an effective bosonic Hamiltonian on a super cell containing 16 hexagons, yielding $16\times63=1008$ excitation bands.
The lowest bands are shown in \panelref{fig:3}{c}.
While higher-energy modes hybridize and disperse, the lowest band remains exactly flat, corresponding to compact localized excitations on individual hexagons whose gap is not lowered by inter-hexagon hopping.
This flatness results from geometric interference that cancels the relevant hopping amplitudes, as at the Heisenberg point~\cite{schafer_abundance_2023}.
Remarkably, the lowest band remains flat throughout the XXZ line from the XX point ($J_z=0$) to the Heisenberg point ($J_z=J$).

The inset of \panelref{fig:3}{c} shows the minima of the three lowest flat bands (red) and the lowest dispersive band (black) as a function of $J_z$.
Since the excitation gap is smallest at the XX point, a hexagonal VBC that is locally stable there remains locally stable against these excitations throughout the XXZ line and in its vicinity.
This motivates the schematic phase diagram in \panelref{fig:1}{a}.

\paragraph*{Implications for materials  ---} 
Our results are relevant to cerium-based dipolar-octupolar pyrochlores, whose nearest-neighbor interactions are described by an XYZ Hamiltonian and which are the focus of extensive searches for low-temperature QSI states~\cite{smithExperimentalInsightsQuantum2025}.
Of particular interest is Ce$_2$Zr$_2$O$_7$, which shows no magnetic long-range order down to the lowest experimentally considered temperature $\sim20\,\rm mK$~\cite{gaudet_quantum_2019,Gao2019,smith_case_2022,bhardwaj_sleuthing_2022,smith_quantum_2023,smith_single_2025,gao2025}.
Fits to high-temperature  heat capacity and magnetic susceptibility data yield nearest-neighbor couplings $(J_x,J_y,J_z)=(0.064,0.063,0.011)\,\mathrm{meV}$~\cite{smith_case_2022}.
These parameters lie well outside the perturbatively controlled QSI regime~\cite{gingrasQuantumSpinIce2014,seeing_the_light,pyrochlore_photons_balents}, which requires one dominant antiferromagnetic coupling.
Repeating our calculations for an XXZ approximation to Ce$_2$Zr$_2$O$_7$, with $J_x$ and $J_y$ set to their mean, yields only minor differences from the XX model~\cite{SM}, supporting the persistence of the hexagon state at material-relevant parameters.

\begin{figure}[t]
  \centering
  \includegraphics[width=\columnwidth]{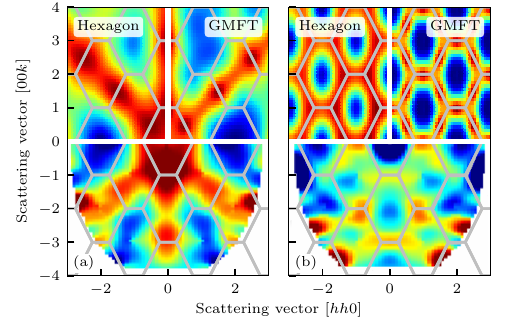}
  \caption{
    Spin-flip (left) and non-spin-flip (right) neutron-scattering channels for Ce$_2$Zr$_2$O$_7$.
    The upper-left panels show results from the second-order hexagonal expansion for $(J_x,J_y,J_z)=(0.0635, 0.0635, 0.011)$ meV with mixing angle $\theta=0$, averaged over all stacking directions.
    The data correspond to the difference between $45$ mK and $10$ K and include the dipolar-octupolar form factor.
    The upper-right panels show GMFT results kindly provided by the authors of Ref.~\cite{chern_pseudofermion_2024} (Figs. 6e and 6f)~\cite{note_formfactor}.
    The lower panels show the experimental data from Ref.~\cite{smith_case_2022}, obtained using the same temperature subtraction.
  }
  \label{fig:4}
\end{figure}

This raises the question of whether the proposed VBC state is compatible with existing experimental observations.
We first compare the neutron scattering structure factor in \autoref{fig:4}, shown for the spin-flip (left) and non-spin-flip (right) channels.
The upper-left panels show the second-order hexagon NLCE~\cite{SM,placke2023exotic,yahne_dipolar_2024,smith_single_2025}, averaged over all stacking directions, while the upper-right panels show the $U(1)$ QSI result obtained from gauge mean-field theory (GMFT) in Ref.~\cite{chern_pseudofermion_2024}.
The latter assumes the emergent fractional charges of QSI and therefore represents the expected scattering from such a phase.
The lower panels show measurements on Ce$_2$Zr$_2$O$_7$ from Ref.~\cite{smith_case_2022}.

Remarkably, NLCE and GMFT yield qualitatively similar structure factors, yet neither quantitatively reproduces the experiment.
In the spin-flip channel, both exhibit radial streaks of high intensity in the $[hhk]$ plane, also visible experimentally.
However, the experimental diagonal streaks occur at different angles, while the vertical streak shows stronger radial intensity variations.
In the non-spin-flip channel, NLCE and GMFT are again qualitatively similar, displaying hexagonal intensity patterns but opposite weight distributions along the zone boundary: the NLCE intensity is maximal at the hexagon corners, whereas the GMFT intensity peaks at the edge centers.
The experimental structure factor differs more substantially, showing diffuse peaks near the first-Brillouin-zone boundaries without a clear hexagonal pattern.

A key distinction between QSI and VBC states lies in their low-energy excitations and resulting low-temperature specific heat.
The hexagon state has gapped, localized excitations and therefore exhibits activated behavior.
Our DMRG calculation for the XXZ Hamiltonian of Ce$_2$Zr$_2$O$_7$ yields a gap of $0.012(7)\,\mathrm{meV}$ (see SM~\cite{SM}).
In contrast, QSI hosts gapless emergent photons, resulting in a  cubic specific heat as $T\to0$.
Recent measurements on Ce$_2$Zr$_2$O$_7$ remain inconclusive, since neither the activated nor cubic fit clearly outperforms the other~\cite{gao2025}.
Activated fits yield $\Delta\approx97$ and $156\,\mathrm{mK}$, depending on the functional form (see End Matter), both consistent with the DMRG estimate of $139(81)\,\mathrm{mK}$.

\paragraph*{Discussion ---}
Our results provide compelling evidence for a hexagonal VBC over a finite region of the pyrochlore antiferromagnet phase diagram and show that this state offers a viable alternative interpretation of existing observations in Ce$_2$Zr$_2$O$_7$.
In particular, current experimental data do not unambiguously distinguish a hexagonal VBC from a QSI phase.
This ambiguity calls for caution in interpreting signatures attributed to quantum spin liquids and underscores the importance of confronting competing ground-state scenarios with experiment on equal footing.
Further measurements capable of distinguishing the gapped excitations of the VBC from the gapless emergent photon of QSI will be essential to resolve the ground state of Ce$_2$Zr$_2$O$_7$.

The possibility that Ce$_2$Zr$_2$O$_7$ hosts a hexagonal VBC raises the question of how this state emerges upon cooling.
A transition into the hexagonal state requires (i) spontaneous selection of one of three possible stacking axes and (ii) establishment of the full layered ordering pattern through higher-order effective interlayer couplings generated by thermal fluctuations.
In real materials, the large unit cell may render this ordering particularly susceptible to disorder and domain formation, limiting hexagonal correlations to short range and smearing associated heat-capacity signatures.
Such effects could potentially contribute to the broad low-temperature specific-heat feature observed experimentally in Ce$_2$Zr$_2$O$_7$ (see inset of  \autoref{fig:5}).
Understanding this ordering process and its sensitivity to disorder poses an interesting statistical-mechanics problem for future work.

\begin{acknowledgments}
\paragraph*{Acknowledgments ---}
We thank the authors of Refs.~\cite{smith_case_2022,chern_pseudofermion_2024} for sharing the data shown in \autoref{fig:4}, and the authors of Refs.~\cite{Gao2019,gao2025,kirschbaum_2025_kjwds-rmm82} for sharing the specific-heat data shown in \autoref{fig:5}.
R.S. acknowledges support from the DFG under Project No. 575641691.
M.G. acknowledges a University Research Chair from the University of Waterloo.
I.H. was supported  by the J\'anos Bolyai Research Scholarship of the Hungarian Academy of Sciences.  I.H. and J.R. were supported by the Alexander von Humboldt Foundation in the framework of the Research Group Linkage Programme funded by the German Federal Ministry of Research, Technology and Space.
Simulations were conducted using DanceQ~\cite{DanceQ,DanceQ_code} and SyTen~\cite{hubig:_syten_toolk,hubig17:_symmet_protec_tensor_networ}.
\end{acknowledgments}

\bibliography{ref.bib}

\section*{End Matter}
\begin{figure}[h]
  \centering
  \includegraphics[width=\columnwidth,height=6cm]{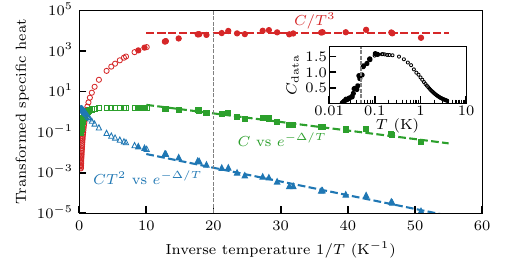}
    \caption{
   Specific heat of Ce$_2$Zr$_2$O$_7$, from Fig. 5 of Refs.~\cite{gao2025,kirschbaum_2025_kjwds-rmm82} (which also includes data from Ref.~\cite{Gao2019}).
   Shown is a cubic fit, $C=\gamma T^3$ (red circles) by plotting $C/T^3$, and two activated forms, $C=\gamma T^{-2}e^{-\Delta/T}$ (blue triangles) by plotting $CT^2$, and $C=\gamma e^{-\Delta/T}$ (green squares).
   The fits are obtained for $T\leq50\,\rm mK$.
   The fitted gaps are $\Delta\approx 97$ (green) and $156\,\rm mK$ (blue) for the activated forms.
   The inset shows the specific heat versus temperature.
  }
  \label{fig:5}
\end{figure}

In \autoref{fig:5}, we fit the specific-heat data reported in Refs.~\cite{gao2025,kirschbaum_2025_kjwds-rmm82}, which also includes data from Ref.~\cite{Gao2019}, below $50\,\rm mK$ using three physically motivated forms, with $\gamma$ and $\Delta$ as fitting parameters:
\begin{align}
    C_{\rm fit} &= \gamma T^3 & \rm (red)\label{eq:fit1}\\
    C_{\rm fit} &= \gamma \exp\left(-\frac{\Delta}{T}\right)& \rm (green)\label{eq:fit2}\\
    C_{\rm fit} &= \frac{\gamma}{T^2} \exp\left(-\frac{\Delta}{T}\right)& \rm (blue).\label{eq:fit3}
\end{align}

The first fitting form captures the cubic temperature dependence expected for a gapless, linearly dispersing photon mode in three dimensions. 
The second and third forms describe activated behavior in gapped systems, where $\Delta$ is the excitation gap. 
They differ by a $T^{-2}$ prefactor.
Neglecting this prefactor yields a simpler empirical fitting form that may be adequate at very low temperature in which the exponential dependence dominates. 
The third form incorporates the prefactor arising from the thermal population of gapped excitations.
A fit of cubic form [red; \autoref{eq:fit1}] was already presented in Fig.~5 of Ref.~\cite{gao2025} and a fit of the activated behavior without the prefactor [green; \autoref{eq:fit2}] in the supplement of Ref.~\cite{gao2025}.

In \autoref{fig:5}, the $y$-axis shows the specific heat rescaled according to the respective fitting forms: $C/T^3$ for \autoref{eq:fit1}, $CT^2$ for \autoref{eq:fit3}, and the unscaled specific heat $C$ for \autoref{eq:fit2}. 
On a logarithmic $y$-axis, all three fitting forms are expected to yield straight lines when plotted against inverse temperature. The $\gamma T^3$ behavior gives a horizontal line (red), whereas the nonzero slopes of the two activated forms are determined by their respective gaps $\Delta$.
We find that none of the three fitting forms provides a substantially better description of the data than the others. 
The available specific-heat data therefore do not allow us to distinguish between gapped and gapless scenarios. The two activated fits yield estimates of the excitation gap, if present, of $\Delta \approx 97\,\mathrm{mK}$ (green) and $\Delta \approx 156\,\mathrm{mK}$ (blue).
For comparison, our DMRG calculations yield a gap estimate of $\Delta = 139(81)\,\mathrm{mK}$.

\FloatBarrier

\clearpage
\onecolumngrid

\setcounter{equation}{0}
\setcounter{figure}{0}
\setcounter{table}{0}
\setcounter{section}{0}
\renewcommand{\theequation}{S\arabic{equation}}
\renewcommand{\thefigure}{S\arabic{figure}}
\renewcommand{\thetable}{S\arabic{table}}
\renewcommand{\thesection}{S\arabic{section}}
\renewcommand{\citenumfont}[1]{S#1}    
\renewcommand{\bibnumfmt}[1]{[S#1]}    
\renewcommand{\theHequation}{S\arabic{equation}}
\renewcommand{\theHfigure}{S\arabic{figure}}
\renewcommand{\theHtable}{S\arabic{table}}
\renewcommand{\theHsection}{S\arabic{section}}

\begin{center}
  {\large\textbf{Supplemental Material for\\[2pt] ``Hexagonal Ground States of Spin-1/2 XXZ Pyrochlore Antiferromagnets:\\[3pt] Implications for Cerium-based Dipolar-Octupolar  Pyrochlores''}}\\[10pt]
  Robin Sch\"afer,$^{1}$ Imre Hagym\'asi,$^{2}$ Rajiv R. P. Singh,$^{3}$ Michel J. P. Gingras,$^{4,5}$ Johannes Reuther$^{6,7}$\\[6pt]
  {\small\itshape
   $^{1}$Department of Physics, Harvard University, Cambridge, MA 02138, USA\\
   $^{2}$Institute for Solid State Physics and Optics, HUN-REN Wigner Research Centre for Physics, Budapest H-1525 P.O. Box 49, Hungary\\
   $^{3}$Department of Physics, University of California, Davis, California 95616, USA\\
   $^{4}$Department of Physics and Astronomy, University of Waterloo, Waterloo, Ontario, N2L 3G1, Canada\\
   $^{5}$Waterloo Institute for Nanotechnology, University of Waterloo, Waterloo, Ontario, N2L 3G1, Canada\\
   $^{6}$Helmholtz-Zentrum Berlin f\"ur Materialien und Energie, Hahn-Meitner-Platz 1, 14109 Berlin, Germany\\
   $^{7}$Dahlem Center for Complex Quantum Systems and Fachbereich Physik, Freie Universit\"at Berlin, Arnimallee 14, 14195 Berlin, Germany
   }
\end{center}

\subsection{Stability of the hexagon state along the XXZ line}
\begin{figure*}[h]
  \centering
  \includegraphics[width=\textwidth]{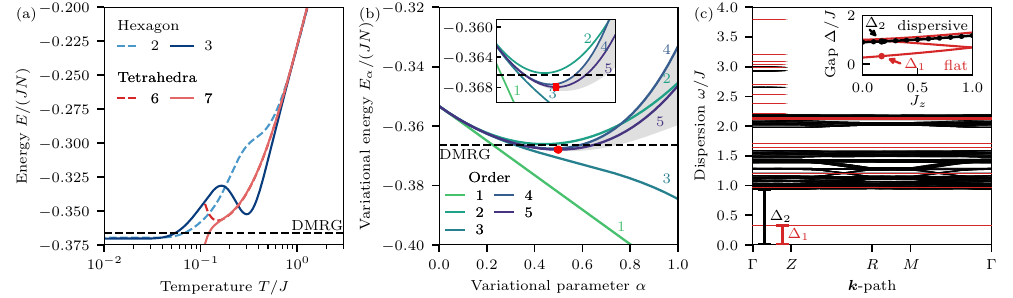}
  \caption{Stability of the hexagon state at $J_z=\kappa J_x=\kappa J_y$, corresponding to the nearest-neighbor approximation for Ce$_2$Zr$_2$O$_7$~\protect\citeSM{smith_case_2022S}.
As in \autoref{fig:3} of the main text, we show:
(a) Energy per site as a function of temperature, obtained using the numerical linked-cluster expansion (NLCE)~\protect\citeSM{schaefer_pyrochlore_2020S,schaefer_magnetic_2022S}, with tetrahedron (red) and hexagon (blue) expansions. 
The corresponding DMRG reference is shown in black.
(b) Variational energy obtained by dressing the product state of hard hexagons, see \autoref{eq:Psi_alpha}.
(c) Excitation dispersion obtained using multi-boson theory~\protect\citeSM{multiboson_sachdevS} along the momentum-space path shown in \autoref{fig:A2}.
Flat bands are shown in red; dispersive bands are shown in black.
The inset shows the three lowest flat bands (red) and the lowest dispersive band (black) as a function of $J_z$.
The approximate parameter for Ce$_2$Zr$_2$O$_7$ is marked with a dot.
}
  \label{fig:A1}
\end{figure*}

We perform the same calculations as in \autoref{fig:3} of the main text for the approximate nearest-neighbor couplings estimated for Ce$_2$Zr$_2$O$_7$~\citeSM{smith_case_2022S}, with $(J_x,J_y,J_z)=(J,J,\kappa J)\approx (J,J,0.17J)$, where $\kappa= 0.011/0.0635$.
These include numerical linked-cluster expansions (NLCE) using hexagon and tetrahedron expansions~\citeSM{schaefer_pyrochlore_2020S,schaefer_magnetic_2022S}, variational dressing of the valence-bond crystal~\citeSM{schafer_abundance_2023S}, and calculations of the excitation dispersion within multi-boson theory~\citeSM{multiboson_sachdevS}.
Based on the results at the Heisenberg point from Ref.~\citeSM{schafer_abundance_2023S}, the XX point discussed in the main text, and the data presented in \autoref{fig:A1}, we expect the gapped hexagon crystal to remain stable along the entire XXZ line and its vicinity.

\begin{figure}[t]
  \centering
  \includegraphics[width=0.5\columnwidth]{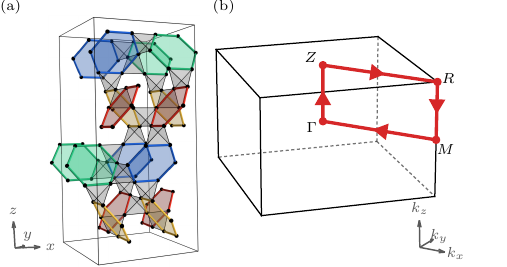}
  \caption{
  Super cell and momentum-space path through the first Brillouin zone used to compute the multi-boson band structure shown in \panelref{fig:A1}{c} and Fig.~3 of the main text.
(a) The super cell contains 16 hexagons (96 sites) and is spanned by the lattice vectors $\mathbf{a}_1=(1,-1,0)$, $\mathbf{a}_2=(1,1,0)$, and $\mathbf{a}_3=(0,0,3)$ in units of the cubic lattice constant.
(b) First Brillouin zone of the super cell with the momentum-space path $\Gamma \to Z \to R \to M \to \Gamma$, where $\Gamma=(0,0,0)$, $Z=(0,0,\tfrac12)$, $R=(\tfrac12,\tfrac12,\tfrac12)$, and $M=(\tfrac12,\tfrac12,0)$ are given in units of the reciprocal lattice vectors.
  }
  \label{fig:A2}
\end{figure}

Note that we use a super cell containing 16 hexagons (96 sites) with orthogonal lattice vectors, which simplifies the calculations compared to using the translationally invariant 48-site unit cell with non-orthogonal lattice vectors.
Consequently, we obtain $(2^6-1)\cdot 16=1008$ bands.
The super cell and its hexagon arrangement are shown in \panelref{fig:A2}{a}.
The momentum-space path along which the band structure in \panelref{fig:A1}{c} is computed follows $\Gamma=(0,0,0)\to Z=(0,0,\tfrac12)\to R=(\tfrac12,\tfrac12,\tfrac12)\to M=(\tfrac12,\tfrac12,0)\to\Gamma$, with coordinates given in units of the reciprocal lattice vectors of the super cell.
This path is illustrated in \panelref{fig:A2}{b}.

\begin{figure}[t]
  \centering
  \includegraphics[width=0.5\columnwidth]{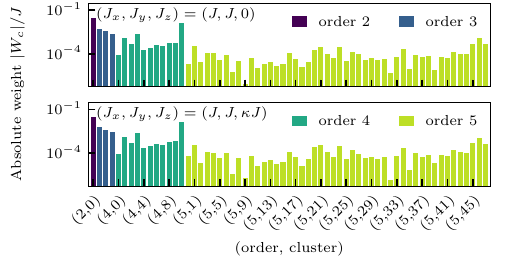}
  \caption{
  Absolute value of the ground-state cluster weight $\vert W_c\vert/J$ for each cluster of order two to five in the hexagon expansion.
  The top panel refers to the XX model with $(J_x,J_y,J_z)=(J,J,0)$ and the lower panel refers to the nearest-neighbor model for Ce$_2$Zr$_2$O$_7$ with $J_z=\kappa J\approx 0.17J$.
  The parentheses on the $x$-axes show the order and cluster index of each topologically inequivalent cluster.
  }
  \label{fig:A3}
\end{figure}

We further provide details on the convergence of the NLCE algorithm at low temperatures.
The accessible system sizes can be increased using Krylov methods at zero temperature~\citeSM{DanceQS,DanceQ_codeS}.
In \autoref{fig:A3}, we show the cluster weights of the ground-state energy for orders two to five of all topologically distinct clusters constructed from connected hexagons.
The weight characterizes the contribution of each cluster to the ground-state energy (up to an embedding factor) and is obtained by systematically subtracting the contributions of smaller subclusters.
We find that the weights for both the XX model and the Ce$_2$Zr$_2$O$_7$ approximation are extremely small, ranging from approximately $10^{-3}$ to $10^{-5}$ for clusters of order five (containing 30 spins).
This indicates that the ground-state energy of clusters composed of hard hexagons connected by tetrahedral bonds is already very well approximated by smaller clusters.
In fact, even two coupled hexagons provide a remarkably good approximation.

In \autoref{fig:3} of the main text, we extend the hexagon expansion to fourth order by employing Krylov methods at finite temperatures.
Thermodynamic observables are typically computed from the full spectrum obtained by exact diagonalization (e.g., using Householder transformations), which scales as $\mathcal{O}(d^3)$, where $d$ denotes the dimension of the largest symmetry block.
This approach does not exploit the sparsity of the Hamiltonian.
An alternative that would benefit from the sparsity is finite-temperature Lanczos~\citeSM{FTL_1994S}.
However, the statistical uncertainties of this method are too large for the NLCE calculations, as they are amplified by the exponentially growing embedding factors.
To avoid these statistical errors, we instead compute the imaginary-time evolution of every basis state.
This approach reduces the computational scaling to $\mathcal{O}(d^2)$, albeit with a large prefactor.
To the best of our knowledge, this is the first application of this ansatz within the NLCE framework and it allows us to push to fourth order.

\subsection*{Structure factor computed with the numerical linked-cluster expansion}
This section describes how we obtain the diffuse neutron scattering signal using NLCE.
For a single cluster expansion, such as a tetrahedron-based expansion or an expansion for a single realization of the hexagonal crystal, a detailed step-by-step procedure for computing the neutron scattering within NLCE is provided in the appendix of Ref.~\citeSM{smith_single_2025S}.
The challenge for the hexagonal crystals is that there are of order $2^L$ distinct configurations (where $L$ denotes the linear system size) over which we need to average.
However, since the states only exhibit short-range spin correlations, we expect a second-order NLCE approximation to capture the dominant contributions to the structure factor (as it also provides a good prediction of the ground-state energy).

The first-order approximation is obtained by averaging over the four types of hexagons (red, yellow, green, and blue in \autoref{fig:1} of the main text).
This follows from the fact that each realization of the hexagonal crystal contains an equal number of hexagons of each type.
We compute the spin-spin correlations $\langle S_i^\alpha S_j^\beta\rangle_T$ at a given temperature $T$, with $\alpha,\beta=x,y,z$ and $i,j=1,\ldots,6$ for each hexagon.
Their combined contribution corresponds to 24 pyrochlore lattice sites.
When computing the neutron scattering structure factor, we account for the respective sublattice indices and the appropriate dipolar-octupolar form factors.
Further details, including the form factors, are provided in Refs.~\citeSM{placke2023exoticS,yahne_dipolar_2024S,smith_single_2025S}.

The second-order contribution, which accounts for the weak inter-hexagon coupling, is obtained in a similar manner.
There are 24 distinct hexagon pairs, each of which occurs with equal probability when averaging over all possible realizations of the hexagonal crystal.
These 24 pairs can be identified as follows.
Each pair of coupled hexagons is connected through either an up- or a down-pointing tetrahedron.
Each tetrahedron contains three pairs of opposite dimers, and each dimer can be part of two distinct hexagons.
Consequently, there are four possible arrangements of non-overlapping hexagons for each pair of opposite dimers, yielding a total of $2\cdot3\cdot4=24$ distinct hexagon pairs.
For each pair, we compute the spin-spin correlations within the two-hexagon cluster and subtract the contributions of the individual hexagons, following the NLCE procedure described in the appendix of Ref.~\citeSM{smith_single_2025S}.
The combined contribution of the 24 hexagon pairs corresponds to 48 pyrochlore lattice sites and must be normalized accordingly.
This normalization follows from the fact that each hexagon is coupled to six neighboring hard hexagons and (when accounting for double counting) contributes three hexagon pairs.
Hence, the 24 hexagon pairs correspond to eight hexagons which contain a total of 48 pyrochlore lattice sites.

\subsection*{Additional DMRG results}
\paragraph*{Absence of nematic order.} 
To probe for nematic order, we used both single-site DMRG with subspace expansion and two-site DMRG with bond dimensions up to $\chi=10\,000$ (with $U(1)$ symmetry) and up to $\chi=3000$ (without symmetries) \citeSM{hubig_2015S,hubig17:_symmet_protec_tensor_networS}. 
The simulations without an imposed spin symmetry were performed on small pyrochlore clusters containing $N=32$ and $48$ sites. 
They converged to the same ground state and the same energy as the $U(1)$-symmetric simulations. 
Without $U(1)$ symmetry imposed, a spin-nematic state could in principle develop. 
However, the corresponding nematic correlators, e.g. $\langle S^+_iS^+_j\rangle$, vanish, so we find no indication of a spin-nematic phase on these clusters.

\paragraph*{Smaller system sizes.} 
We evaluate the 32-, 48-, and 64-site clusters in addition to the $N=384$-site cluster.
Notably, the 32- and 48-site clusters include loops of length four through the periodic boundaries, which dominate the physics and do not reflect the bulk.
Hence, our DMRG simulations for 32- and 48-site clusters find strong chain-like correlation patterns along these loops (not shown).
This finite-size effect has been discussed in Ref.~\citeSM{HagymasiPossibleInversionS}.

\begin{figure}[t]
  \centering
  \includegraphics[width=0.6\columnwidth]{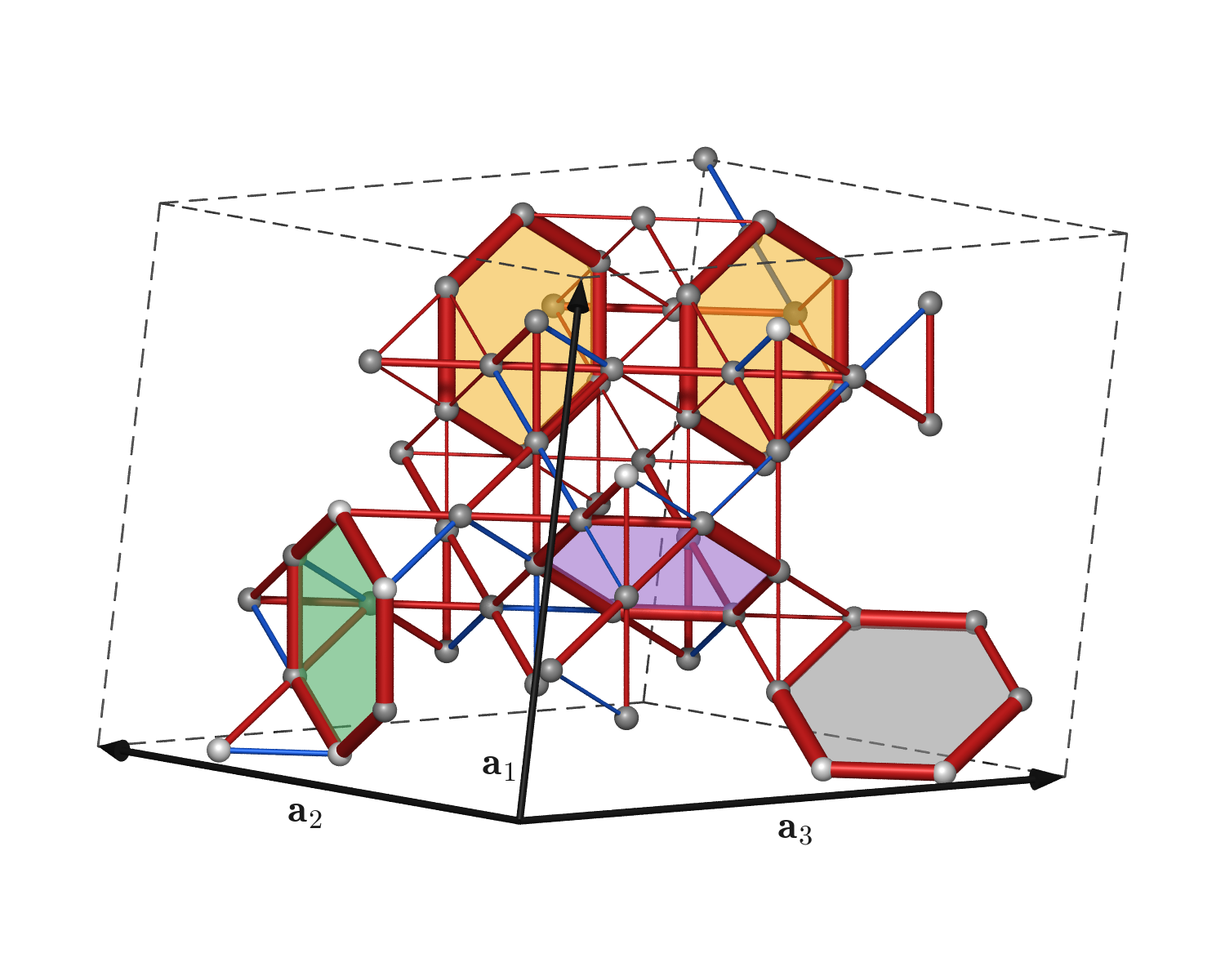}
  \caption{
   Correlated hexagons in the DMRG ground state of the 64-site cluster
at bond dimension $\chi=3000$. 
Tubes connect nearest-neighbor sites, with radius proportional to $|\langle S^x_iS^x_j+S^y_iS^y_j\rangle|$; red (blue) bonds have negative (positive) correlation. 
Shaded hexagons are the most strongly correlated non-overlapping hexagons. 
Their filling is colored by the orientation of the hexagon plane, and their bonds are drawn with twice the radius scale of the other bonds.
The strongest have average bond correlations of $-0.29$, close to the isolated XX hexagon value of $-1/3$.
The dashed parallelepiped is the periodic cell spanned by $\mathbf{a}_1=(1,1,1)$, $\mathbf{a}_2=(1,1,-1)$ and $\mathbf{a}_3=(-1,1,-1)$ (in units of the cubic lattice constant). 
Eight sites, shown in lighter gray, are drawn at an equivalent periodic image, so that every highlighted hexagon appears in one piece and every site is connected to the rest of the drawing.
Bonds across the periodic boundary are omitted.
}  
  \label{fig:A4}
\end{figure}

In the 64-site cluster, the shortest loops that wind around the periodic boundaries contain six sites and therefore compete with (but do not dominate) the elementary hexagonal loops.
Obtaining converged DMRG results for this cluster proved challenging, as the optimization often became trapped in local minima corresponding to states with no discernible pattern of correlations.
However, we find that when we arrange the MPS path along the six-site winding loops, correlations initially develop along those loops but disappear as the bond dimension increases, suggesting that they are unlikely to persist in the ground state.
The lowest-energy states we obtained instead exhibit strongly correlated hexagons, as shown in \autoref{fig:A4}.
The strongest nearest-neighbor correlations, shown by the thickest red bonds, reach $\langle S_i^x S_j^x+S_i^y S_j^y\rangle\approx-0.29$, close to the ground-state value of $-1/3$ for an isolated XX hexagon.
Remarkably, these strongly correlated hexagons emerge even though the 64-site cluster cannot be fully tiled by non-overlapping hexagons, indicating a strong tendency toward hexagon crystallization.

\begin{figure}[ht]
  \centering
  \includegraphics[width=\linewidth]{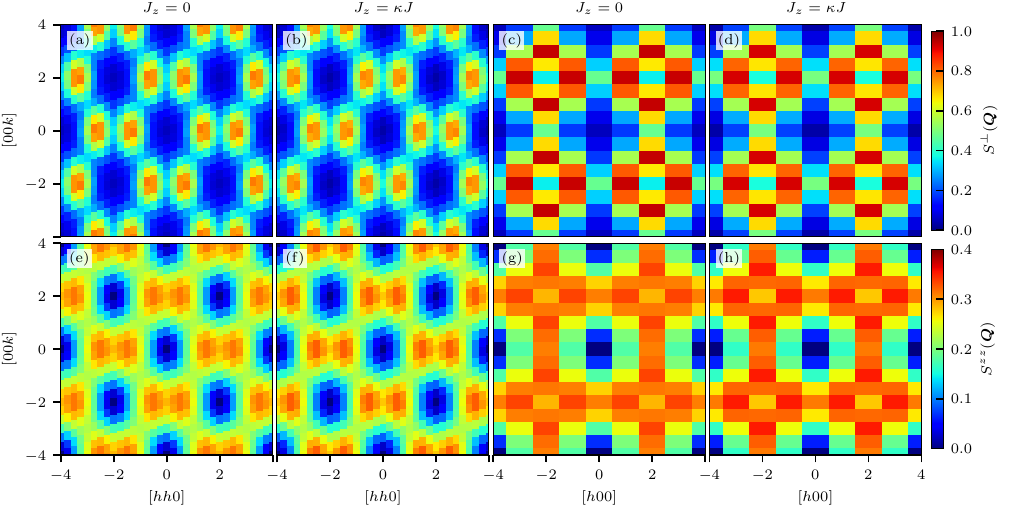}
  \caption{Spin structure factors of the DMRG ground state at $T=0$ for the 384-site cluster at bond dimension $\chi=10\,000$, for the couplings
$(J,J,J_z)$. 
Panels (a), (c), (e), (g) show the pure XX model, $J_z=0$. Panels (b), (d), (f), (h) show $J_z=\kappa J$, with $\kappa\approx0.17$, corresponding to the parameters of Ce$_2$Zr$_2$O$_7$. 
Top row: in-plane spin structure factor $S^{\perp}(\mathbf{Q})$, see \autoref{eq:inplane_ssf}. 
Bottom row: out-of-plane spin structure factor $S^{zz}(\mathbf{Q})$, see \autoref{eq:zz_ssf}. Panels (a), (b), (e), (f) show the $[hhk]$ plane and panels (c), (d), (g), (h) show the $[h0k]$ plane.}
  \label{fig:A5}
\end{figure}

\paragraph*{Structure factor.} 
We present additional DMRG results for the XX and XXZ models on our largest cluster of 384 sites in \autoref{fig:A5}, which shows the equal-time spin structure factors for both models:
\begin{align}
S^{\perp}(\mathbf{Q}) &= \frac{1}{N}\sum_{i,j=1}^{N}
  e^{i\mathbf{Q}\cdot(\mathbf{r}_i-\mathbf{r}_j)}
  \left\langle S^x_iS^x_j + S^y_iS^y_j\right\rangle , \label{eq:inplane_ssf}\\
S^{zz}(\mathbf{Q}) &= \frac{1}{N}\sum_{i,j=1}^{N}
  e^{i\mathbf{Q}\cdot(\mathbf{r}_i-\mathbf{r}_j)}
  \left\langle S^z_iS^z_j\right\rangle ,\label{eq:zz_ssf}
\end{align}
where $\mathbf{r}_i$ is the position of site $i$, and $\mathbf{Q}=\frac{2\pi}{a}(h,k,l)$ with $a$ the cubic lattice constant. 
For the Ce$_2$Zr$_2$O$_7$ parameters, the structure factors obtained from DMRG are practically identical to those in the XX case, as the same hexagon crystal forms.
They differ only due to slight changes in the spin correlations within each hexagon, with stronger $S^zS^z$ correlations ($-0.116$ vs.\ $-0.108$ on hexagon bonds) and 3--5\% higher $S^{zz}(\mathbf{Q})$ maxima.

For completeness, we also provide here the definition of the dimer structure factor shown in Fig. 2 of the main text. 
Using the bond operator $D_{ij}=S^+_iS^-_j+S^-_iS^+_j = 2\left(S^x_iS^x_j+S^y_iS^y_j\right)$ the dimer structure factor is defined as
\begin{equation}
S_D(\mathbf{Q}) = \frac{1}{N_b}\sum_{a,b}
  e^{i\mathbf{Q}\cdot(\mathbf{R}_a-\mathbf{R}_b)}
  \left\langle D_a D_b\right\rangle ,
\end{equation}
where $a=\langle ij\rangle$ and $b=\langle kl\rangle$ run over the $N_b=3N=1152$ nearest-neighbor bonds and $\mathbf{R}_a$ is the midpoint of bond $a$.

\paragraph*{Spin gap.}
The gap quoted in the main text is the spin gap $\Delta = E_0(S^z_{\mathrm{tot}}=1) - E_0(S^z_{\mathrm{tot}}=0)$, where $E_0(S^z_{\mathrm{tot}})$ is the lowest energy in the given $S^z_{\mathrm{tot}}$ sector of the 384-site cluster.
We obtain both energies by extrapolating the DMRG energies in each sector linearly in the inverse bond dimension $1/\chi$ to $1/\chi = 0$, which gives $\Delta = 0.012(7)\,\mathrm{meV}$ for the approximate Ce$_2$Zr$_2$O$_7$ parameters.
The uncertainty arises from the extrapolation.

\makeatletter
\setcounter{NAT@ctr}{0} 
\makeatother
\nociteSM{REVTEX42Control,apsrev42Control}
\bibliographystyleSM{apsrev4-2}
\bibliographySM{ref_supp}

\end{document}